\documentclass[
 reprint, longbibliography,
 preprintnumbers,
 amsmath,
 amssymb,
 aps,
 prstab,
 floatfix,
]{revtex4-1}

\usepackage{graphicx}			
\usepackage{verbatim}			
\usepackage{wasysym}			
\usepackage{mathtools}			
\usepackage[makeroom]{cancel}		
\usepackage{dcolumn}			
\usepackage{hyperref}			
\usepackage{color}			
\usepackage{hyperref}

\newcommand{\beq}{\begin{equation}}
\newcommand{\eeq}{\end{equation}}

\begin{document}

\title{A Farewell to Beams}
\author{Alexey Burov}
\email{fireflect@gmail.com}
\affiliation{Fermilab, PO Box 500, Batavia, IL 60510-5011}
\date{\today}


\begin{abstract}

This paper is my farewell to the field in which I have spent most of my scientific career—beam physics. It begins with a brief outline of ideas in hadron beam dynamics that seem to merit particular attention and further development. I then switch sharply from a frog’s-eye to a bird’s-eye view, reflecting on physics and its relationship with philosophy—what each gives to the other. The paper closes with a tribute to some of those to whom I owe my life in science.

\end{abstract}


\pacs{00.00.Aa ,
      00.00.Aa ,
      00.00.Aa ,
      00.00.Aa }
\keywords{Suggested keywords}

\maketitle

 



\section{\label{sec:Int}Introduction}

At the threshold of my retirement, I am saying farewell to beam physics and to physics itself as a field of specific problems to be solved. Physics as a subject of philosophical reflection will stay with me, I think, for the rest of my life.

I am leaving because the time has come to concentrate on what matters most to me—philosophy, rational reflection on the largest questions we humans ask about everything and about ourselves.

This farewell paper consists of three rather different parts. The first highlights some ideas worth pursuing in hadron beam dynamics, the main focus of my scientific work. The second is physico-philosophical: it briefly presents my view of the relationship between these two fields of cognition. The third offers personal thanks to some of those to whom I am especially indebted.

\section{\label{SecBD} On beam dynamics} 

I have worked in various areas of beam physics, but chiefly on the collective dynamics of hadron beams in circular machines. This field held a particular interest for me for several reasons. First, the collective dynamics of beams and human crowds have something in common: like a particle, an individual is driven by external forces that are themselves generated by others of the same kind. There are intriguing transformations between the individual and the collective here. Second, I sensed in these problems the potential for beautiful mathematical ideas. The last but not the least, these are precisely the kinds of beams produced by the Fermilab accelerator complex—my laboratory, whose interests were also my own. In this section, I briefly touch on questions in hadron beam dynamics that, in my view, deserve particular attention.

\subsection{\label{SecUTS} Universal Transverse Stabilizer}

In principle, there is a universal stabilizer for collective transverse oscillations in circular accelerators: the electron lens, an electron beam that shares a short section of the main beam’s orbit. The essential condition is that the lens beam must fit inside the main beam in at least one transverse direction. With sufficient current, the nonlinear force of the lens can stabilize the main beam with practically no reduction in the dynamic aperture \cite{ShilAlexBurValPRL2017}.

Since collective instabilities always take many turns to grow, the nonlinear tune spread needed to suppress them is relatively small. Octupoles and other sources of magnetic nonlinearity are highly inefficient in this respect. Their fields are strongest where there are hardly any beam particles. This is why it generally takes many such magnets to stabilize the beam, and why they reduce the dynamic aperture.

In colliders, the incoherent beam–beam tune spread can in principle suppress collective instabilities, so no additional stabilization would be needed during collisions. However, if the beams are not already colliding at injection, electron lenses will provide stabilization in the meantime.

\subsection{\label{SecLS} Longitudinal Stabilization}  

Longitudinal instability can arise either from loss of Landau damping or from a microwave mechanism of the negative-mass type \cite{BurovPRAB2021WeakSC}. In either case, an effective way to prevent spontaneous growth of the longitudinal emittance, large-amplitude collective oscillations, or particle losses is to heat the bunch with suitably tailored RF excitation, following the CERN recipe \cite{Timko2020ControlledBlowup}.

\subsection{Convective Instabilities}

Convective instabilities are transverse bunch oscillations that grow substantially in amplitude from head to tail \cite{BurovConvectivePRAB2019, Burov:2021yxh, Burov:2019myg}. I was fortunate to discover them in 2018 after a particularly fruitful discussion with my longtime friend and colleague Elias Metral of CERN, who was visiting Fermilab. Such instabilities arise when both the wake and space charge parameters are large, as is typical near transition and during transition crossing. In principle, the nonlinearity of an electron lens could suppress these instabilities \cite{Alexahin:2020onv}. Other options are to use octupoles, stay farther from transition, or cross it faster. Adjusting the chromaticity and the damper settings may also help to some extent, though this remains to be studied.

Chromaticity introduces some decoherence within the bunch near transition and may thereby reduce the oscillation amplitude at the tail. On the other hand, chromaticity can drive a weak head-tail instability even far from transition. To explore how best to vary the chromaticity in machines like our Booster, it would be useful to extend the ABS model to include transition crossing.

Bunch-by-bunch dampers, too, can work both ways. They reduce the head-to-tail amplification, which is where their potential benefit lies. But they also provide feedback from the tail to the head, a mechanism for absolute instability. As with chromaticity, the usefulness of dampers in suppressing convective instabilities remains to be established.
        
\subsection{\label{SecLD} Nonlinear Stabilization of Convective Instabilities}

It seems that nonlinearity in the transverse motion should, in principle, suppress convective instabilities through two distinct mechanisms.

The first is our old friend Landau damping \cite{Burov2009PRABErratum}. However, analytical calculations are usually difficult, so in practice the only way to account for Landau damping is through multiparticle simulations, which require considerable care and CPU time. More efficient algorithms may be possible, though they have yet to be found and tested. For example, one could try adding groups of particles to an otherwise purely collective calculation, placing them in regions of phase space where Landau resonances are suspected and seeing how effectively the incoherent motion of the resonant particles absorbs the collective energy.

There seems to be a second mechanism of stabilization, so far undiscussed, arising from the nonlinearity of the coherent oscillations themselves. Since the coherent frequency depends on amplitude, the large difference in oscillation amplitude between the head and the tail detunes the tail from the head, thereby suppressing head-to-tail amplification. 
Neglecting longitudinal motion, the simplest two-particle model gives a very weak dependence of the steady-state tail oscillation amplitude $y_2$ on the head amplitude $y_1$, namely $|y_2| \propto |y_1|^{1/3}$. However, this model is too simplistic, and the mechanism has yet to be studied.




\section{Physics and philosophy}

I now take off my beam physicist’s hat and put on that of an amateur philosopher and historian of physics, as I did during my five-year chairmanship of the Fermi Society of Philosophy \cite{FermiSociety}.

\subsection{From Philosophy to Physics}

I think that the central question facing physics today is that of its value to humanity. This is a philosophical problem, which does not mean it can be answered arbitrarily. Values manifest themselves in the course of history—in the origins, fruits, and declines of human endeavors—and the philosopher’s task is to discern all this and draw lessons from it.

Physics grew from a particular philosophical root; it is no accident that it was called “natural philosophy” and doctoral degrees in science still bear the title Doctor of Philosophy (PhD). That particular philosophy was, figuratively speaking, a synthesis of Athens and Jerusalem—Christian Platonism-Pythagoreanism, which I call the “Pythagorean faith” \cite{BurovBurov2020Metaphysical}. With Kepler, Galileo, and Newton, modern physics emerged as a project of cosmic cognition. The Pythagorean faith gave this project its meaning, audacity, and sacred character by conceiving it as communion with the divine plan of the universe.

This raises a question: can physics survive apart from the source of value that gave it birth and strength? Applied physics probably can, since its value is already established by its usefulness. Fundamental physics, however, has never been motivated by utility, as the reflections of its great pioneers, including Einstein, Heisenberg, and even Feynman, make clear.

It is a common mistake to suppose that curiosity, ambition, or the will to power could provide sufficient motivation for pursuing or funding fundamental physics. Such ordinary passions certainly play a role, but that role has never been primary in this endeavor and could hardly become so.

Since roughly the second half of the twentieth century, the Olympus of physics has been dominated by a worldview known from antiquity and variously called atomism, materialism, naturalism, physicalism, or scientism. Its basic idea is very simple: there is nothing but “atoms and void”—material objects that change and transform into one another; there is no supreme mind.

This doctrine eliminates the transcendent, reducing being to a single, flat level, and so it is nihilistic: values lose their ground, each becoming as arbitrary as any other. Naturalism therefore devalues everything sacred, every great undertaking, whether its adherents intend it or not, whatever they call their worldview, and however they embellish it.

In my view, the scientific community underestimates the significance of this question for the future of its own endeavor, to put it mildly. Inherited values can remain effective for a time even after they have come to be consciously rejected—but such a conflict cannot persist for long. One cannot indefinitely keep sawing away at the branch one is sitting on.

\subsection{From Physics to Philosophy}

Having received its seed capital from Pythagorean philosophy, physics fulfilled its founders’ hopes beyond all expectations—so much so that its triumphs eclipsed its source. When the eclipse recedes, the extraordinary vindication of the Pythagorean faith by its fruits will become visible to many, I hope. Can philosophy gain anything further from physics?

Let me focus on just one insight that philosophical reflection on physics can yield—the remarkable character of the physical laws, which combine the simplicity of mathematical principles with compatibility with life. These two qualities pull in opposite directions. Were the laws slightly simpler, their constants would hardly be tunable to permit life: even at the present level of simplicity, the number of requirements for life considerably exceeds the number of dimensionless physical constants available for fine-tuning, making the system of constraints severely overdetermined. Were the laws slightly more complex, they would hardly be discoverable by humanity: even at their present level of complexity, the discoveries seem to have been made at the very limits of human genius. The known laws thus occupy a narrow minimax of complexity, which is precisely what made them discoverable \cite{BurovBurov2016Genesis}.

We therefore inhabit not merely an anthropic universe but a “Pythagorean” one, whose laws allow both the emergence of sapient beings and their discovery of those very laws across a cosmic range of parameters and with astonishing precision. The universe looks as though its creator wanted it to be Pythagorean. Related ideas are discussed in greater detail in my recently published article “Unreasonable Effectiveness of Physics in Biology” \cite{BurovTsvelik2026Biology}, coauthored with the distinguished physicist Alexei Tsvelik of BNL.

This is physics’ gift in return to its parent philosophy—one of several, and among the most significant. I count what I have understood and managed to say about it among the greatest successes of my life.

\begin{acknowledgments}

There is not enough room here to name everyone to whom I owe my scientific career, so I must limit myself to the people who have meant the most to me.

First and foremost, I am grateful to my mother Maria, my paternal grandmother Liza, and my wife Toma, all of whom passed away long ago. Their love and faith in my abilities played an immense role in my life.

I thank my university teacher Evgeny Perevedentsev of the Budker Institute of Nuclear Physics. The care he took with the beauty of a solution to a physics problem, right down to his handwriting and the sketches he drew, made a lasting impression on me.

I am grateful to my first research advisor, Slava Derbenev, for his tireless efforts to share with me as much of his understanding of physics as he could. Sometimes it worked \cite{Burov:2000hb, Burov:2001sg, Burov:2009zz}!

In 1993–1994, at Luigi Tecchio’s invitation, I spent a year in Italy at the Legnaro laboratory (Padova), working on the design of CRYSTAL, a storage ring for crystalline beam studies \cite{Tecchio:1997rt}. The project was never realized, but that research taught me a great deal, including the important skill of writing scientific papers. I have the warmest memories of Luigi and the group, especially Giovanni Bisoffi, who taught me Italian during our pre-lunch runs—{\it corsi in corsa}. Through Giovanni, I met a remarkable priest in Rome, Claudio Gugerotti, now a cardinal; our conversations remain unforgettable.

The memory of Slava Danilov is especially dear to me. He gave me invaluable help when I moved to the United States; my first PRL paper was coauthored with him \cite{Burov:1998zf}. Our close friendship lasted until his untimely death.

I remember the late Jim MacLachlan with gratitude. Andrei Gerasimov, my longtime philosophical interlocutor, advised Jim to invite me to Fermilab. Jim did so in 1997 and became my first supervisor in the United States. My work at Fermilab began alongside Jim on an ambitious project to cool relativistic antiprotons with electrons \cite{Nagaitsev:2005jr}. Sergei Nagaitsev soon became its leader. My many discussions with Jim, Sergei, and Sasha Shemyakin helped me greatly in understanding the challenges and finding solutions in my area of responsibility. The project owed its success to the insight and ingenuity of the remarkable team led by Sergei. After the antiproton program had ended, at Sergei’s suggestion I took up the problem of transverse collective motion of multibunch proton beams slipping past one another and found an elegant solution \cite{BurovCoupledBeamPRAB}.

Over the course of my career, my most important scientific collaborator was Valeri Lebedev \cite{Burov:2002gi, Burov:2002gj, Burov:2006ji, Burov:2011zz, BurLebPRAB2009, Lebedev:2017dcs, ChaoTignerHandbook2nd}, who left for Dubna in 2021. His extraordinary intuition, superb grasp of both theoretical and experimental physics, and the ease of talking with him—all this made our collaboration exceptionally fruitful. Sadly, differences in our worldviews brought it to an end.

My years at CERN (2011–2013) as a long-term visitor from Fermilab were marked by friendly and stimulating discussions with Elias Metral and Elena Shaposhnikova. During those years, I conceived a universal algorithm for calculating transverse beam stability in a collider; it was implemented and successfully benchmarked \cite{BurovNHT}. The continuing conversations with Elias led me in 2018 to the idea of convective instabilities \cite{BurovConvectivePRAB2019}, untangling the knot of contradictions between theory and observations. Elena’s work on longitudinal instabilities, which we discussed over the years, played an important role in shaping my understanding of this area of beam dynamics.

My special thanks go to Vladimir Shiltsev for his exceptional breadth of understanding, the energy with which he pursues new ideas, his interest in history in general and in the history of physics in particular, and—last but not least—the cheerful, friendly atmosphere he always creates. When we first met at BINP, I was drawn to Vladimir at once, all the more so for his love of Pushkin and his intimate knowledge of the works of “the sun of Russian literature.” Imagine my delight and surprise when, a few years ago, Vladimir told me he had completed a new English translation of {\it Eugene Onegin}! One of my fondest memories with Vladimir is our work on the PRL paper on the Landau electron lens, in the wonderful company of Yuri Alexahin (sadly, no longer with us) and Sasha Valishev \cite{ShilAlexBurValPRL2017}.

Working with younger colleagues has been a source of special joy to me. During his years at Fermilab, Tim Zolkin was my most constant partner in conversation on all manner of questions in science and philosophy. Our paper on TMCI with space charge \cite{ZolkinBurovPandeyPRAB2018} was a significant step toward the discovery of convective instabilities. I was overjoyed when Alex Macridin’s Synergia simulations confirmed my asymptotic analytical results for modes in the strong space charge regime \cite{MacridinPRAB2015}. Rob Ainsworth and his colleagues did much the same experimentally using his {\it waker} in the Recycler ring \cite{Ainsworth:2022gac}.

More recently, I have come to work closely with Rob’s former student Cristhian Gonzalez-Ortiz, now a postdoc, and with Jacob Dulya, a PhD student from the University of Chicago. I am pleased that both are taking up my ideas, methods, and models in beam dynamics.

Turning to my philosophical pursuits, I thank the Foundational Questions Institute (FQxI) and its then director Max Tegmark for the prize awarded to “Genesis of a Pythagorean Universe,” my essay coauthored with my son Lev, in the 2015 competition \cite{BurovBurov2016Genesis}. This award is especially significant to me for two reasons. First, it recognized a work refuting Tegmark’s own multiverse hypothesis. Second, to my knowledge, this was one of very few explicitly theistic essays—perhaps the only one—ever to receive an FQxI prize.

I am grateful to the participants in the Fermi Society of Philosophy \cite{FermiSociety} for their talks, questions, and attention to the issues raised. It was an interesting project that demonstrated the potential of such intellectual groups within the scientific community. For the technical support, I am especially grateful to my principal philosophical interlocutor, my son Lev Burov. My philosophical articles, some coauthored with Lev, can be found on the website he created, with English and Russian sections \cite{PythagoreanUniverse}.

I leave Fermilab with a wealth of wonderful memories and will gladly offer advice if asked in the future. I hope my memory will serve me well in doing so, although my mind will be fully occupied with philosophical questions.

Fermilab is operated by Fermi Forward Discovery Group, LLC under Contract No. 89243024CSC000002 with the U.S. Department of Energy, Office of Science, Office of High Energy Physics. 

The views expressed in this paper are those of the author and do not necessarily reflect those of Fermilab, Fermi Forward Discovery Group, LLC, or the U.S. Department of Energy.

\end{acknowledgments}

\bibliography{bibfile}			
\end{document}